\pdfoutput=1
\documentclass[journal]{IEEEtran}

\usepackage{amsmath,amssymb,bm,amsthm,graphicx,booktabs,cite}
\usepackage[T1]{fontenc}
\usepackage[colorlinks=true,linkcolor=blue,citecolor=blue,urlcolor=blue]{hyperref}
\hypersetup{
  pdftitle={Noise-Aware Spatial Sampling of Magnetic Flux Leakage Fields With Circular Sensor Arrays},
  pdfauthor={Siyu You, Boyuan Gu, Shengbo Xu, Shuaiqi Cheng, Huayi Gou}
}

\newtheorem{theorem}{Theorem}
\newcommand{\E}{\mathbb E}
\newcommand{\ii}{\mathrm i}
\newcommand{\Z}{\mathbb Z}

\newcommand{\UnifiedGridC}{57}
\newcommand{\UnifiedGridN}{189}
\newcommand{\UnifiedMstar}{28}
\newcommand{\UnifiedJstar}{32}
\newcommand{\UnifiedCertCoefRMS}{0.00491}
\newcommand{\UnifiedActualCoefRMS}{0.00482}
\newcommand{\UnifiedSpatialRMS}{0.293}
\newcommand{\UnifiedCertSpatial}{0.299}
\newcommand{\UnifiedFull}{0.293}
\newcommand{\UnifiedFraction}{34.4}
\newcommand{\UnifiedCRBAng}{3.03\times 10^{-4}}
\newcommand{\UnifiedCRBAx}{0.00310}
\newcommand{\UnifiedMLDevAng}{4.49}
\newcommand{\UnifiedMLDevAx}{2.94}

\newcommand{\NoiseMinCN}{625}

\newcommand{\SlotPropMaxErr}{5.54\times 10^{-7}}
\newcommand{\FiniteDeltaGShort}{0.130}
\newcommand{\FiniteDeltaGLong}{0.0132}
\newcommand{\FiniteDeltaCShort}{0.130}
\newcommand{\FiniteDeltaCLong}{0.0132}
\newcommand{\FiniteBoundShort}{0.426}
\newcommand{\FiniteBoundLong}{0.315}
\newcommand{\FiniteActualShort}{0.212}
\newcommand{\FiniteActualLong}{0.293}
\newcommand{\NominalProj}{0.500}
\newcommand{\RawRMS}{0.5}

\newcommand{\DipEnd}{6.18\times 10^{-11}}

\begin{document}

\title{Noise-Aware Spatial Sampling of Magnetic Flux Leakage Fields With Circular Sensor Arrays}

\author{Siyu~You, Boyuan~Gu, Shengbo~Xu, Shuaiqi~Cheng, and Huayi~Gou%
\thanks{The authors are with the University of Electronic Science and Technology of China, Chengdu 611731, China (corresponding author: Siyu You, e-mail: \href{mailto:siyuyou0504@gmail.com}{siyuyou0504@gmail.com}).}}

\maketitle

\begin{abstract}
Magnetic flux leakage (MFL) inspection of cylindrical ferromagnetic structures such as pipelines and wire ropes commonly uses a circular array of $C$ sensors scanned over $N$ axial positions. Raising $C$ or $N$ recovers finer defect detail and sharpens localization, but increases hardware and data overhead, especially since adding circumferential sensors $C$ is costlier than adding axial samples $N$. Rather than selecting $(C, N)$ empirically, we develop a physics-based spatial sampling framework grounded in exterior cylindrical magnetostatics. Starting from a coupled angular--axial lift-off decay bound, we combine field attenuation with sensor noise to define the observable spatial band. Because unfiltered point sensors still fold out-of-band harmonics into this band, we next derive a computable alias-plus-noise error bound that translates target reconstruction accuracy and finite-scan mismatch into a concrete sampling grid $(C, N)$. Since defect localization relies on spatial derivatives that amplify residual aliasing, we further formulate an alias-aware Fisher information matrix and Cram\'er--Rao bound (CRB) to assess template-based localization precision on the chosen grid. Certified grids use at most $4.7\%$ more samples than a finite flat-spectrum benchmark. In surface-charge slot simulations, a hardware-weighted design achieves $4.6$~dB spatial denoising using $3.86$ times the samples of the $49\times57$ nominal grid, and empirical localization standard deviations are within $4.5\%$ of the CRB. Overall, this framework provides a quantitative analytical basis for balancing hardware cost, reconstruction fidelity, and localization precision in circular-array MFL sensor design.
\end{abstract}


\section{Introduction}\label{sec:intro}

\IEEEPARstart{M}{agnetic} flux leakage (MFL) inspection detects flaws by magnetizing a ferromagnetic component and measuring the field escaping around local discontinuities \cite{shi2015}. Requiring no couplant and supporting fast noncontact scanning, MFL is widely used on pipelines, steel wire ropes, and rods. Circular arrays place $C$ sensors evenly around the circumference and sample $N$ axial positions to map the two-dimensional leakage field \cite{yang2025a}. Increasing $C$ or $N$ captures finer spatial detail and improves defect localization, but sharply raises hardware cost, data volume, and transmission overhead. Balancing acquisition overhead against recoverable field information when selecting $C$ and $N$ is therefore central to MFL sensor design.

Three physical effects govern MFL signal quality: lift-off blurs fine spatial variations, sensor noise buries weak modes, and point sensors cannot low-pass filter high-frequency detail before sampling, allowing unresolved variations to fold back into the measured field. Analyzing MFL fields in the spatial frequency domain is thus a natural starting point \cite{yang2025b}. Li \emph{et al.} \cite{li2018} applied the Fourier transform to a magnetic-dipole model to show how slot width governs spectral zeros, Aziz \emph{et al.} \cite{aziz2019} analyzed the frequency response of a moving two-dimensional defect, and Wang \emph{et al.} \cite{wang2021} combined dipole theory with Fourier analysis to linearize lift-off decay. While these studies clarify how defect geometry and lift-off shape the MFL spectrum, they assume the field is already adequately captured. In sensor design, the question comes earlier: given lift-off, sensor noise, and expected defect strength, how many circumferential sensors and axial samples preserve useful information without oversampling?

Related sampling questions have been studied in neighboring fields. Roth \emph{et al.} \cite{roth1989} linked stand-off and signal-to-noise ratio (SNR) to spatial resolution in planar magnetic imaging, while Bucci and Gennarelli \cite{bucci2012} used field bandwidth for nonredundant cylindrical scans. In MFL inspection, however, sensor pitch and spatial sampling resolution are still typically addressed empirically via flaw detectability or image fusion \cite{murshudov2021,you2025} rather than analytical rules. In circular-array processing, Belloni and Koivunen \cite{belloni2006} analyzed finite-array aliasing bias for propagating waves, whereas exterior MFL fields obey Laplace's equation and decay rapidly with lift-off before sampling. Spatial harmonics also support defect localization: Shiku \emph{et al.} \cite{shiku2023} located cracks in steel rods from radial-field Fourier coefficients measured by shaped coils, and later added sparsity under noise \cite{shiku2026}. With discrete point sensors, however, nominal sampling still admits out-of-band folding, which spatial derivatives amplify during defect localization.

To turn these constraints into concrete choices of $(C,N)$, this paper makes three analytical contributions. First, we derive a coupled angular--axial exponential bound on cylindrical lift-off decay (Section~\ref{sec:prop}) and combine it with sensor noise to enclose the observable spatial band and its nominal sample counts (Section~\ref{sec:support}). Second, we bound nearby aliases with the coupled bound and the remaining infinite tail geometrically, yielding a computable error bound that selects $(C,N)$ and accounts for finite-scan mismatch (Section~\ref{sec:alias}). Third, we formulate a multicomponent Fisher information matrix retaining coherent derivative aliasing for template-based angular--axial localization on the chosen grid (Section~\ref{sec:loc}), and verify each stage numerically (Section~\ref{sec:val}).

\section{Exterior Field Propagation and Lift-Off Decay}\label{sec:prop}

\begin{figure}[!t]
\centering
\includegraphics[width=0.76\columnwidth]{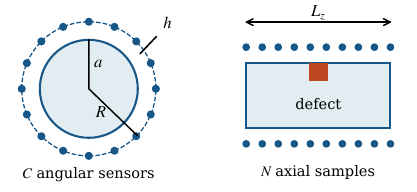}
\caption{Circular MFL acquisition geometry. At radius $R=a+h$, $C$ circumferential sensors sample $B_\theta(R,\theta_c,z_j)$ over $N$ axial positions, and additive noise produces the measurements in \eqref{eq:samples}.}
\label{fig:signal_model}
\end{figure}

To determine how densely the leakage field must be sampled, we first quantify how fast fine circumferential and axial variations decay across the lift-off gap. Fig.~\ref{fig:signal_model} shows the cylindrical geometry: all magnetic sources and material boundaries lie inside a reference cylinder of radius $a$, while $C$ uniformly spaced sensors sit at radius $R=a+h$ (lift-off $h>0$) and sample $N$ axial positions over a spatial period $L_z$.

Assume the exterior region $r\ge a$ is homogeneous with permeability $\mu_0$, source-free, current-free, and carries zero net circulation around the cylinder. The exterior field then admits a single-valued scalar potential satisfying $\bm B=-\mu_0\nabla\Phi$ and $\nabla^2\Phi=0$, with its nonconstant part decaying as $r\to\infty$. Expanding $\Phi$ over an axial period $L_z$ gives
\begin{equation}
 \Phi(r,\theta,z)=\sum_{m,\ell\in\Z}\phi_{m\ell}(r)
 e^{\ii(m\theta+k_\ell z)},\qquad k_\ell=\frac{2\pi\ell}{L_z},
 \label{eq:series}
\end{equation}
where $m$ is the angular order and $k_\ell$ is the axial wavenumber. With $n=|m|$, separation yields $r^2\phi''+r\phi'-(m^2+k_\ell^2r^2)\phi=0$ \cite{dlmf}. Radial decay selects the modified Bessel function $K_n$, giving the radial transfer from $a$ to $R$:
\begin{equation}
 H_{m\ell}=\frac{K_n(|k_\ell|R)}{K_n(|k_\ell|a)},\quad \ell\ne0;\qquad
 H_{m0}=\left(\frac{a}{R}\right)^n,\quad m\ne0,
 \label{eq:H}
\end{equation}
where the constant $(0,0)$ mode is an irrelevant gauge. Applying $\bm B=-\mu_0\nabla\Phi$ yields $b^q_{m\ell}=g_q(m,k_\ell)\phi_{m\ell}(a)$ at $r=R$ for $q\in\{r,\theta,z\}$, where
\begin{align}
 g_r&=-\mu_0|k_\ell|\frac{K_n'(|k_\ell|R)}{K_n(|k_\ell|a)},\nonumber\\
 g_\theta&=-\mu_0\frac{\ii m}{R}H_{m\ell},\qquad
 g_z=-\mu_0\ii k_\ell H_{m\ell},
 \label{eq:g}
\end{align}
and $g_r=\mu_0 n H_{m0}/R$ at $\ell=0$. Equation~\eqref{eq:g} shows that $B_\theta$ is blind to axisymmetric modes ($m=0$) and $B_z$ is blind to axially uniform modes ($\ell=0$). Crucially, all defect geometry and ferromagnetic behavior inside $r<a$ are encoded in the reference spectrum at $r=a$ (bounded later by $\Gamma$), whereas propagation across the source-free air gap $r\ge a$ is independent of the internal constitutive law.

We develop the sampling rules in Section~\ref{sec:design} for $B_\theta$ and retain all three components $\{B_r,B_\theta,B_z\}$ for localization in Section~\ref{sec:loc}. Setting $t=a/R<1$, \eqref{eq:g} implies that the $B_\theta$ coefficients $b^a_{m\ell}$ at $r=a$ and $b_{m\ell}$ at $r=R$ obey $b_{m\ell}=T_{m\ell}b^a_{m\ell}$ with $T_{m\ell}=tH_{m\ell}$ for $m\ne0$. Because a modified Bessel ratio cannot be inverted in closed form to find a noise-limited cutoff nor summed directly over infinite alias indices, we replace $H_{m\ell}$ by an explicit exponential upper bound, \eqref{eq:joint}, while preserving angular--axial coupling.

For $n=|m|$ and $x>0$, combining the modified-Bessel ratio inequality \cite{segura2011} with $K_n'=-K_{n+1}+nK_n/x$ gives $-K_n'(x)/K_n(x)\ge\sqrt{1+n^2/x^2}$. Setting $x=|k_\ell|r$ yields $-\partial_r\log K_n(|k_\ell|r)\ge\sqrt{k_\ell^2+m^2/r^2}$. Integrating across $[a,R]$ establishes $H_{m\ell}\le e^{-I_{m\ell}}$, and multiplying by $t$ yields the coupled attenuation bound
\begin{equation}
 b_{m\ell}=T_{m\ell}b^a_{m\ell},\qquad
 0<T_{m\ell}=tH_{m\ell}\le U_{m\ell}:=t\,e^{-I_{m\ell}},
 \label{eq:joint}
\end{equation}
where $I_{m\ell}=\int_a^R\sqrt{k_\ell^2+m^2/r^2}\,dr$. Equality holds at $\ell=0$ by \eqref{eq:H}, and we set $U_{0\ell}=0$ for $m=0$. Physically, $\sqrt{k_\ell^2+(m/r)^2}$ is the local total spatial wavenumber at radius $r$, so integrating it across $[a,R]$ measures cumulative coupled attenuation across the lift-off layer.

\section{Noise-Aware Sampling Design}\label{sec:design}

Using \eqref{eq:joint}, choosing $(C,N)$ involves two linked steps: using sensor noise to define the observable spatial band, and sampling densely enough to keep unresolved high-frequency modes from folding back into that band.

\subsection{Observable Spatial Band}\label{sec:support}

Suppose the reference field at $r=a$ obeys a spectral envelope $|b^a_{m\ell}|^2\le\Gamma$, estimated from a defect model or calibration scan. Sampling $B_\theta$ uniformly at $C$ angles and $N$ axial steps gives
\begin{equation}
 y_{cj}=B_\theta\!\left(R,\frac{2\pi c}{C},\frac{jL_z}{N}\right)+\epsilon_{cj},\quad
 \epsilon_{cj}\overset{\mathrm{iid}}{\sim}\mathcal N(0,\sigma^2).
 \label{eq:samples}
\end{equation}
The $CN$-normalized two-dimensional DFT averages out independent sensor noise, lowering per-mode noise variance to $\nu_{CN}=\sigma^2/(CN)$. A mode is reliably observable only when its modal SNR $\rho_{m\ell}=|b_{m\ell}|^2/\nu_{CN}$ meets a detection threshold $\gamma>0$.

Define $D_{CN}=\Gamma CN/(\gamma\sigma^2)$ and logarithmic lift-off $\alpha=\log(R/a)$. Combining \eqref{eq:joint} with $\rho_{m\ell}\ge\gamma$ requires $D_{CN}t^2 e^{-2I_{m\ell}}\ge1$. Since $I_{m\ell}\ge\max\{|m|\alpha,|k_\ell|h\}$, every observable nonblind mode lies inside
\begin{align}
 |m|&\le M^\star=\left\lfloor\frac{\log D_{CN}}{2\alpha}-1\right\rfloor,
 \label{eq:M}\\
 |k_\ell|&\le K^\star=\frac{\tfrac12\log D_{CN}-\alpha}{h}.
 \label{eq:K}
\end{align}
If $M^\star<1$, no $B_\theta$ mode rises above threshold. Otherwise, the highest observable axial index is $J^\star=\lfloor K^\star L_z/(2\pi)\rfloor$.

\begin{figure}[!t]
\centering
\includegraphics[width=0.64\columnwidth]{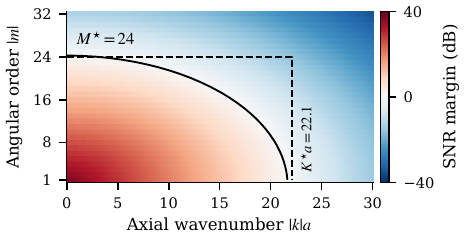}
\caption{Exact Bessel noise-aware modal support and its rectangular enclosure from \eqref{eq:M}--\eqref{eq:K}.}
\label{fig:support}
\end{figure}

This enclosure is robust to envelope uncertainty: inflating $\Gamma$ conservatively by $\kappa\ge1$ ($\Gamma\leftarrow\kappa\Gamma$) widens the cutoff only logarithmically before rounding,
\begin{equation}
 \Delta M^\star\approx\frac{\log\kappa}{2\alpha},\qquad
 \Delta K^\star=\frac{\log\kappa}{2h}.
 \label{eq:envelope_sensitivity}
\end{equation}
Placing all modes in a retained band $\mathcal S=\{(m,\ell):|m|\le M,|\ell|\le J\}$ into distinct DFT bins requires at least the nominal Nyquist counts
\begin{equation}
 C\ge 2M+1,\qquad N\ge 2J+1.
 \label{eq:nyquist}
\end{equation}
Replacing the exact Bessel observable region with \eqref{eq:M}--\eqref{eq:K} adds little overhead. In Fig.~\ref{fig:support} at fixed modal noise variance $\nu$ ($D=\Gamma/(\gamma\nu)=10^4$, $h/a=0.2$), \eqref{eq:M}--\eqref{eq:K} give $M^\star=24$ and $K^\star a=22.1$. For $a=10$ mm and $L_z=80$ mm, this requires $49\times57$ nominal samples versus $49\times55$ for the exact Bessel hull ($3.6\%$ overhead).

In the small-lift-off regime ($h/a\to0$ at fixed $D>1$), \eqref{eq:M} reduces to
\begin{equation}
 C_{\rm proj}=2M^\star+1=\frac{a}{h}\log D+O(1),
 \label{eq:scaling}
\end{equation}
confirming that required circumferential sensor count scales inversely with lift-off. When per-sample noise $\sigma^2$ is fixed instead of $\nu$, adding samples increases $D_{CN}$ through array gain and uncovers weaker modes. Because $(M^\star,J^\star)$ grow only logarithmically with $CN$ while \eqref{eq:nyquist} grows linearly in $(C,N)$, a self-consistent grid satisfying \eqref{eq:M}--\eqref{eq:nyquist} always exists and can be identified across candidate $(C,N)$.

\subsection{Controlling Aliasing and Selecting the Grid}\label{sec:alias}

Meeting \eqref{eq:nyquist} prevents in-band overlap, but does not eliminate aliasing. Because point sensors lack an analog spatial anti-aliasing filter, unresolved modes $(m+pC,\ell+qN)$ fold into every retained bin $(m,\ell)\in\mathcal S$, giving the normalized DFT coefficient
\begin{equation}
 \widetilde b_{m\ell}=b_{m\ell}+A_{m\ell}+\xi_{m\ell},\qquad
 A_{m\ell}=\sum_{(p,q)\ne(0,0)}b_{m+pC,\ell+qN},
 \label{eq:alias}
\end{equation}
where $\xi_{m\ell}$ is zero-mean DFT noise with variance $\nu_{CN}$. Unlike random noise, $A_{m\ell}$ is a coherent bias that can become large even when individual tail modes lie below the noise floor. Suppressing $|A_{m\ell}|$ therefore requires choosing $(C,N)$ beyond \eqref{eq:nyquist} to push the nearest aliases deeper into the attenuated tail.

Bounding $|A_{m\ell}|$ involves a trade-off: a separable exponential bound sums in closed form via geometric series but overestimates nearby aliases by ignoring angular--axial coupling, whereas $U_{uv}$ in \eqref{eq:joint} is tight near $\mathcal S$ yet lacks a closed-form infinite sum. We resolve this trade-off by starting from a loose closed-form sum over all aliases and then tightening the nearby terms using \eqref{eq:joint}.

\begin{theorem}[Coefficient error from unfiltered samples]\label{thm:alias}
Set $\lambda=\alpha/2$, $\tau=\pi h/L_z$, and $V_{uv}=t\,e^{-\lambda|u|-\tau|v|}$. For $|u|<G/2$, define
\begin{equation}
 S_s(u,G)=e^{-s|u|}+\frac{2\cosh(su)}{e^{sG}-1}.
 \label{eq:sum}
\end{equation}
For truncation order $P$ and $(m,\ell)\in\mathcal S$, let $\mathcal A^P_{m\ell}=\{(u,v)=(m+pC,\ell+qN):(p,q)\ne(0,0),\,|u|,|v|\le P\}$, and define
\begin{align}
 E^{\rm sep}_{m\ell}&=\sqrt\Gamma\,t\bigl[S_\lambda(m,C)S_\tau(\ell,N)
 -e^{-\lambda|m|-\tau|\ell|}\bigr],\nonumber\\
 E^P_{m\ell}&=E^{\rm sep}_{m\ell}
 -\sqrt\Gamma\sum_{(u,v)\in\mathcal A^P_{m\ell}}(V_{uv}-U_{uv}).
 \label{eq:aliasbound}
\end{align}
Then the alias bias and total coefficient MSE obey
\begin{equation}
\begin{aligned}
 |A_{m\ell}|&\le E^P_{m\ell},\\
 \E|\widetilde b_{m\ell}-b_{m\ell}|^2
 &=|A_{m\ell}|^2+\nu_{CN}\le (E^P_{m\ell})^2+\nu_{CN}.
\end{aligned}
 \label{eq:mse}
\end{equation}
\end{theorem}
\begin{proof}
Since $I_{uv}\ge\max\{\alpha|u|,h|k_v|\}\ge\lambda|u|+\tau|v|$, \eqref{eq:joint} implies $U_{uv}\le V_{uv}$. Summing $V_{uv}$ over $(p,q)\ne(0,0)$ via $\sum_{p\in\Z}e^{-s|u+pG|}=S_s(u,G)$ yields $E^{\rm sep}_{m\ell}/\sqrt\Gamma$. Subtracting $\sum_{\mathcal A^P_{m\ell}}(V_{uv}-U_{uv})$ replaces $V_{uv}$ with $U_{uv}$ on $\mathcal A^P_{m\ell}$ while keeping the separable sum as a rigorous upper bound on the infinite tail. Applying the triangle inequality to \eqref{eq:alias} and adding zero-mean noise variance proves \eqref{eq:mse}.
\end{proof}

Let $R_{\rm coef}=|\mathcal S|^{-1}\sum_{\mathcal S}\E|\widetilde b_{m\ell}-b_{m\ell}|^2$ be the mean coefficient MSE across $\mathcal S$. For a target coefficient RMS $\varepsilon$, a candidate grid $(C,N)$ must satisfy \eqref{eq:nyquist} and
\begin{equation}
 \frac{1}{|\mathcal S|}\sum_{(m,\ell)\in\mathcal S}(E^P_{m\ell})^2
 +\frac{\sigma^2}{CN}\le\varepsilon^2.
 \label{eq:design}
\end{equation}
A grid satisfying \eqref{eq:nyquist} and \eqref{eq:design} is called certified. Given $(h,\Gamma,\sigma^2)$ and $\varepsilon$, one fixes $(M,J)$ or updates $(M^\star,J^\star)$ self-consistently from \eqref{eq:M}--\eqref{eq:K}, then searches integer grids satisfying \eqref{eq:nyquist} and \eqref{eq:design} (e.g., $P=400$)---optionally with a spatial-error cap---to minimize $CN$ or a hardware--scan cost $c_C C+c_N N$.

For spatial reconstruction $\widehat f=\sum_{\mathcal S}\widetilde b_{m\ell}e^{\ii(m\theta+k_\ell z)}$ of $f=B_\theta(R,\theta,z)$ on $\Omega=[0,2\pi)\times[0,L_z)$ under $\|f\|_\Omega^2=(2\pi L_z)^{-1}\int_\Omega|f|^2$, Parseval's identity gives
\begin{equation}
 \E\|\widehat f-f\|_\Omega^2
 =|\mathcal S|R_{\rm coef}+\mathcal T,\qquad
 \mathcal T=\sum_{(m,\ell)\notin\mathcal S}|b_{m\ell}|^2,
 \label{eq:spatial}
\end{equation}
where $|\mathcal S|R_{\rm coef}\le|\mathcal S|\varepsilon^2$ and $\mathcal T$ is the omitted out-of-band energy.

For finite nonperiodic scans, let $d=f-f_p$ denote the difference between the actual field $f$ and a periodic reference $f_p$, with discrete and continuous mismatch budgets $\delta_g^2=(CN)^{-1}\sum_{c,j}|d(\theta_c,z_j)|^2$ and $\delta_c=\|d\|_\Omega$. With $A_{\mathcal S}=\sum_{\mathcal S}(E^P_{m\ell})^2$ and omitted energy $\mathcal T_p$ of $f_p$, discrete and continuous Parseval plus the triangle inequality generalize \eqref{eq:spatial} to
\begin{equation}
 (\E\|\widehat f-f\|_\Omega^2)^{1/2}
 \le \sqrt{(\sqrt{A_{\mathcal S}}+\delta_g)^2+|\mathcal S|\nu_{CN}+\mathcal T_p}
       +\delta_c,
 \label{eq:finite}
\end{equation}
which tightens when guard regions keep $\delta_g$ and $\delta_c$ small.

\section{Localization Precision and Grid Verification}\label{sec:loc}

Choosing $(C,N)$ via \eqref{eq:design} bounds the coefficient error, but MFL inspection ultimately locates flaws in angle and axial position. Because localization relies on spatial field derivatives---weighting each harmonic by $m$ or $k_\ell$---a grid adequate for field amplitude can still lose localization precision under high-frequency aliasing. We therefore derive the localization limit for any grid $(C,N)$ and component subset $\mathcal Q\subseteq\{r,\theta,z\}$ as a second design check.

Consider a known, smooth, real periodic defect template shifted by $\bm\eta=(\varphi,z_0)^T$, with modal vector $\bm b_{m\ell}=\bm g_{\mathcal Q}(m,k_\ell)\phi_{m\ell}(a)\in\mathbb C^{|\mathcal Q|}$ at $r=R$. Assume independent zero-mean Gaussian spatial noise with component covariance $\bm\Sigma\succ0$. Define $\bm v_{m\ell}=(m,k_\ell)^T$ and let $\mathcal B$ be a complete set of $C\times N$ DFT residue indices (e.g., $-\lfloor C/2\rfloor\le m\le\lfloor(C-1)/2\rfloor$, and similarly for $\ell$). Under sampling, aliased harmonics and their displacement derivatives add coherently within each residue.

\begin{theorem}[Alias-aware localization information]\label{thm:information}
For each residue $(m,\ell)\in\mathcal B$, write $u=m+pC$, $v=\ell+qN$, and define the $|\mathcal Q|\times2$ aliased derivative matrix
\begin{equation}
 \bm D_{m\ell}(\bm\eta)=\sum_{p,q\in\Z}\bm b_{uv}\bm v_{uv}^{T}
 e^{-\ii\bm v_{uv}^{T}\bm\eta}.
 \label{eq:derivativealias}
\end{equation}
The Fisher information matrix and local CRB for any unbiased estimator $\widehat{\bm\eta}$ are
\begin{equation}
\begin{aligned}
 \bm{\mathcal I}(\bm\eta)&=CN\sum_{(m,\ell)\in\mathcal B}\operatorname{Re}\{\bm D_{m\ell}(\bm\eta)^{H}\bm\Sigma^{-1}\bm D_{m\ell}(\bm\eta)\},\\
 \operatorname{Cov}(\widehat{\bm\eta})&\succeq\bm{\mathcal I}(\bm\eta)^{-1},
\end{aligned}
 \label{eq:information}
\end{equation}
when $\bm{\mathcal I}(\bm\eta)$ is nonsingular. If the template is bandlimited within \eqref{eq:nyquist} (no aliasing), the phase cancels and
\begin{equation}
 \bm{\mathcal I}=CN\sum_{m,\ell}w_{m\ell}\bm v_{m\ell}\bm v_{m\ell}^{T},\qquad
 w_{m\ell}=\bm b_{m\ell}^{H}\bm\Sigma^{-1}\bm b_{m\ell}.
 \label{eq:resolvedinformation}
\end{equation}
\end{theorem}
\begin{proof}
Shifting by $\bm\eta$ multiplies harmonic $(u,v)$ by $e^{-\ii\bm v_{uv}^T\bm\eta}$, and differentiating the aliased sum gives $-\ii\bm D_{m\ell}(\bm\eta)$. The Gaussian spatial Fisher information is the $\bm\Sigma^{-1}$-weighted sum of derivative outer products \cite{kay}, which Parseval's identity for the $CN$-normalized DFT transforms into \eqref{eq:information} with factor $CN$. Without aliasing, each residue holds at most one nonzero mode, canceling the phase and yielding \eqref{eq:resolvedinformation}.
\end{proof}

Theorem~\ref{thm:information} shows how $(C,N)$ governs template-based localization in three ways. First, if $C$ or $N$ is too small, aliased cross-terms in \eqref{eq:derivativealias} make precision depend on sub-grid position $\bm\eta$ and can inflate the CRB. Second, once aliasing is suppressed under fixed per-sample noise, \eqref{eq:resolvedinformation} scales linearly with $CN$ (standard deviations improve as $1/\sqrt{CN}$). Moreover, $\bm\eta$ is locally identifiable iff active vectors ($w_{m\ell}>0$) span $\mathbb R^2$, and extra independent components add positive semidefinite information while offsetting the blind sets in \eqref{eq:g}. Third, lift-off decay selects the most informative orders: for a $k_\ell=0$ conjugate pair $\pm m$ in $B_\theta$ with $|b^a_{m0}|^2=\Gamma$ and noise variance $\sigma^2$,
\begin{equation}
 \mathcal I_{\varphi\varphi}^{(m)}=
 \frac{2CN\Gamma}{\sigma^2}m^2e^{-2\alpha(m+1)}.
 \label{eq:informationpeak}
\end{equation}
Maximizing $2\log m-2\alpha(m+1)$ places the peak at $m=1/\alpha\approx a/h$, where derivative sensitivity ($m^2$) balances lift-off decay ($e^{-2\alpha m}$). Thus $C$ must keep aliasing negligible well past $m\approx a/h$. In design, one checks the grid from \eqref{eq:design} inside \eqref{eq:information} and increases $C$ or $N$ if tighter localization is needed. When defect geometry is unknown, \eqref{eq:information} serves as an optimistic benchmark conditional on the template and noise covariance.

\begin{figure}[!t]
\centering
\includegraphics[width=0.68\columnwidth]{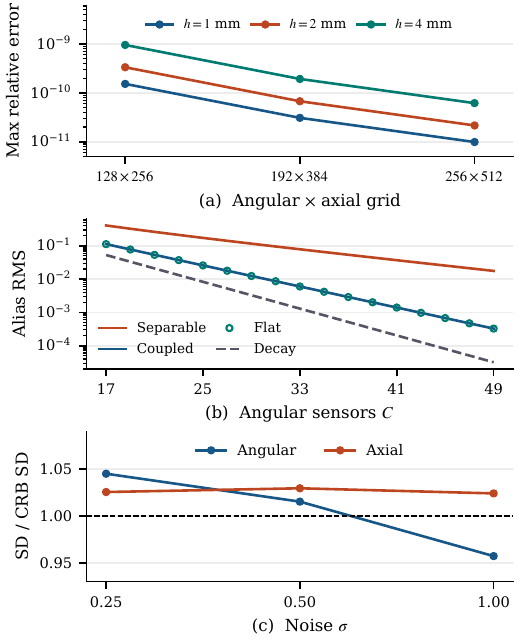}
\caption{Numerical validation of (a) field-propagation convergence, (b) separable versus coupled alias bounds, and (c) empirical localization standard deviation relative to the alias-aware CRB.}
\label{fig:validation}
\end{figure}

\section{Numerical Validation}\label{sec:val}

We validate each stage of the framework on a cylinder of radius $a=10$ mm and baseline period $L_z=80$ mm, using a finite-size sector slot as the primary benchmark. Following the analysis structure, we test exterior propagation and Theorem~\ref{thm:alias}, noise-aware grid selection and finite-scan mismatch, and Theorem~\ref{thm:information}.

\subsection{Propagation Accuracy and Coupled Alias Bound Tightness}

We first verify \eqref{eq:g} for point sources and finite defects, then compare $E^P_{m\ell}$ against $E^{\rm sep}_{m\ell}$. For two opposite axial dipoles at $(6,0,37)$ mm and $(4,4,43)$ mm at $h=1,2,4$ mm, refining the grid to $256\times512$ reduces the maximum componentwise relative $L^2$ error against periodic image summation to $\DipEnd$ [Fig.~\ref{fig:validation}(a)]. Beyond point dipoles, we model a sector slot with opposite unit surface charges on its axial faces ($z'=40\pm1$ mm, $7.5\le r'\le9.5$ mm, $|\theta'|\le0.1$ rad). Across all three components and $h=1,2,4$ mm, the maximum relative transfer error of \eqref{eq:g} is $\SlotPropMaxErr$. These residuals are numerical. Reconstruction accuracy is therefore governed by aliasing and noise. Below, the 80-mm periodic non-flat slot spectrum is normalized to $\Gamma=\max|b^a_{m\ell}|^2=1$.

We next test Theorem~\ref{thm:alias} at $h=2$ mm and $\Gamma=1$ for $(M,J)=(8,5)$ with $N=129$. As $C$ rises from $17$ to $49$ [Fig.~\ref{fig:validation}(b)], $E^{\rm sep}_{m\ell}$ reaches $0.0176$ at $C=49$, over $50\times$ looser than the true coherent alias RMS ($3.27\times10^{-4}$) of a flat spectrum. Using it directly would therefore force unnecessary oversampling. By contrast, $E^P_{m\ell}$ tracks the flat-spectrum curve closely (matching $3.27\times10^{-4}$ at $C=49$) while remaining about one order of magnitude above the decaying spectrum.

\subsection{Alias- and Noise-Limited Grids, Weighted Design, and Finite Scans}

Table~\ref{tab:design} summarizes grids selected by \eqref{eq:design} for $(M,J)=(8,5)$, $\Gamma=1$, $\sigma=0.5$, and $\varepsilon=0.02$ ($P=400$). On the nominal Nyquist grid ($17\times11$), both aliasing and noise exceed $0.02$. At small lift-offs ($h/a=0.1,0.2$), high-order harmonics remain strong and grid size is driven by alias suppression. At larger lift-off ($h/a=0.4$), the air gap acts as a natural low-pass filter, shifting the bottleneck to noise averaging: the certified grid ($31\times21=651$) nears the pure-noise floor $CN\ge\NoiseMinCN$ (and shrinks to $19\times17$ at $\sigma=0.05$). Across all lift-offs, the certified grid uses at most $4.7\%$ more samples than a flat-spectrum oracle while keeping expected slot coefficient RMS below $0.02$.

\begin{table}[!t]
\centering
\caption{Nominal alias/total coefficient RMS, certified and finite flat-spectrum oracle grids ($\varepsilon=0.02$, $\sigma=0.5$), sample-count ratio, and expected slot coefficient RMS on the certified grid.}
\label{tab:design}
\setlength{\tabcolsep}{3pt}
\begin{tabular}{@{}cccccc@{}}
\toprule
$h/a$ & Nyq. A/T & Cert. & Oracle (flat) & Ratio & Slot\\
\midrule
$0.1$ & $3.362/3.362$ & $59\times 67$ & $57\times 69$ & 1.005 & 0.00795 \\
$0.2$ & $0.5822/0.5833$ & $31\times 39$ & $33\times 35$ & 1.047 & 0.01438 \\
$0.4$ & $0.0637/0.07345$ & $31\times 21$ & $31\times 21$ & 1.000 & 0.01961 \\
 
\bottomrule
\end{tabular}
\end{table}

To reflect hardware constraints, we minimize $10C+N$ at $h/a=0.2$, $\gamma=1$, $\sigma=\RawRMS$, and $\varepsilon=0.02$ subject to \eqref{eq:nyquist}, \eqref{eq:design}, and a projected spatial RMS cap of $0.30$, updating $(M^\star,J^\star)$ self-consistently. This selects $\UnifiedGridC\times\UnifiedGridN$ with $(M^\star,J^\star)=(\UnifiedMstar,\UnifiedJstar)$, revealing a clear trade-off: the costly circumferential count stays at the Nyquist floor ($C=2M^\star+1=\UnifiedGridC$), while nearly threefold axial oversampling retains only $\UnifiedFraction\%$ of the DFT bins to reject out-of-band noise. Across 1000 noise draws on the slot field, empirical coefficient and projected spatial RMS are $\UnifiedActualCoefRMS$ and $\UnifiedSpatialRMS$ (within certified bounds $\UnifiedCertCoefRMS$ and $\UnifiedCertSpatial$), and full-field RMS is $\UnifiedFull$. This is $4.6$ dB below the raw per-sample noise ($\sigma=\RawRMS$), at the cost of $3.86$ times as many samples as the nominal baseline ($49\times57$, projected RMS $\NominalProj$, no denoising).

Testing \eqref{eq:finite} on an isolated slot over the same $\UnifiedGridC\times\UnifiedGridN$ grid highlights a finite-window trade-off. At fixed physical cutoff ($M=28$, with $J=16$ for $L_z=40$ mm and $J=32$ for $L_z=80$ mm, where fixed charge density scales $\Gamma$ from $4$ to $1$), doubling the window cuts finite-scan mismatch $(\delta_g,\delta_c)$ nearly tenfold, from $(\FiniteDeltaGShort,\FiniteDeltaCShort)$ to $(\FiniteDeltaGLong,\FiniteDeltaCLong)$, and tightens the \eqref{eq:finite} bound from $\FiniteBoundShort$ to $\FiniteBoundLong$. At fixed $N=\UnifiedGridN$, however, the longer window raises the number of retained axial modes from $33$ to $65$, so measured full-field RMS rises from $\FiniteActualShort$ to $\FiniteActualLong$ (both strictly below their bounds).

\subsection{Localization Precision on Coarse and Certified Grids}

Finally, Theorem~\ref{thm:information} tests localization under coarse and certified grids. On an undersampled $17\times11$ grid, a modest out-of-band $B_\theta$ mode $(20,12)$ folding onto $(3,1)$ with relative amplitude $-0.15$ is amplified by spatial differentiation in \eqref{eq:derivativealias}. Neglecting this cross-term distorts $\bm{\mathcal I}$ by $36.8\%$ and inflates axial CRB standard deviation by $3.48\times$. On the certified $\UnifiedGridC\times\UnifiedGridN$ grid, aliasing is suppressed and the periodic slot template yields angular and axial CRB standard deviations of $\UnifiedCRBAng$ rad and $\UnifiedCRBAx$ mm at $\sigma=0.5$. Across 300 local maximum-likelihood fits per noise level ($\sigma\in\{0.25,0.5,1\}$), Fig.~\ref{fig:validation}(c) shows empirical standard deviations matching the alias-aware angular and axial CRBs within $\UnifiedMLDevAng\%$ and $\UnifiedMLDevAx\%$ (consistent with 300-trial Monte Carlo variation).

\section{Conclusion}\label{sec:conc}

We developed a physics-based spatial sampling framework for selecting $(C,N)$ in circular-array MFL sensors. Combining coupled cylindrical lift-off decay, sensor noise, and a near-field/tail alias bound keeps certified grids within $4.7\%$ of a flat-spectrum oracle. On a surface-charge slot, hardware-weighted design achieves $4.6$~dB spatial denoising using $3.86$ times the samples of the $49\times57$ nominal grid, alongside verified finite-scan bounds and CRB-consistent localization. Future work will calibrate envelopes and mismatch from physical MFL scans and extend to finite sensor footprints and nonuniform arrays.


\begin{thebibliography}{16}\setlength{\itemsep}{0pt}\setlength{\parskip}{0pt}
\bibitem{shi2015}
Y.~Shi, C.~Zhang, R.~Li, M.~Cai, and G.~Jia, ``Theory and application of magnetic flux leakage pipeline detection,'' \emph{Sensors}, vol.~15, no.~12, pp.~31036--31055, 2015.
\bibitem{yang2025a}
L.~Yang, Z.~Liu, S.~You, and M.~J.~Zuo, ``ILF diagnosis for steel wire ropes based on physical information under uniform circular array,'' \emph{NDT \& E Int.}, vol.~155, Art.~no.~103403, 2025, doi: 10.1016/j.ndteint.2025.103403.
\bibitem{yang2025b}
L.~Yang, S.~You, H.~Zhou, C.~Zhou, H.~Liu, C.~Wang, and Z.~Liu, ``Weak local flaw signal detection based on multiscale phase spectrum reconstruction for steel wire ropes,'' in \emph{Proc. Global Rel. Prognostics Health Manage. Conf. (PHM-Xi'an)}, 2025, pp.~1--8.
\bibitem{li2018}
E.~Li, Y.~Kang, J.~Tang, J.~Wu, and X.~Yan, ``Analysis on spatial spectrum of magnetic flux leakage using Fourier transform,'' \emph{IEEE Trans. Magn.}, vol.~54, no.~8, Art.~no.~6201810, 2018.
\bibitem{aziz2019}
M.~M.~Aziz, R.~Abdulla, and M.~Al-Dujaili, ``Frequency response of a moving two-dimensional defect in magnetic flux leakage inspection,'' \emph{IEEE Magn. Lett.}, vol.~10, pp.~1--4, 2019.
\bibitem{wang2021}
J.~Wang, E.~Li, J.~Wu, and X.~Xu, ``Linearization of the lift-off effect for magnetic flux leakage based on Fourier transform,'' \emph{Meas. Sci. Technol.}, vol.~32, no.~6, Art.~no.~065012, 2021.
\bibitem{roth1989}
B.~J.~Roth, N.~G.~Sepulveda, and J.~P.~Wikswo, ``Using a magnetometer to image a two-dimensional current distribution,'' \emph{J. Appl. Phys.}, vol.~65, no.~1, pp.~361--372, 1989.
\bibitem{bucci2012}
O.~M.~Bucci and C.~Gennarelli, ``Application of nonredundant sampling representations of electromagnetic fields to NF--FF transformation techniques,'' \emph{Int. J. Antennas Propag.}, Art.~no.~319856, 2012.
\bibitem{murshudov2021}
R.~Murshudov, J.~M.~Watson, C.~W.~Liang, J.~Sexton, and M.~Missous, ``Optimising sensor pitch for magnetic flux leakage imaging systems,'' \emph{Insight}, vol.~63, no.~7, pp.~416--421, 2021.
\bibitem{you2025}
S.~You, H.~Gou, L.~Yang, and M.~J.~Zuo, ``Local flaw detection with adaptive pyramid image fusion across spatial sampling resolution for SWRs,'' \emph{IEEE Sensors J.}, vol.~25, no.~12, pp.~22138--22150, 2025, doi: 10.1109/JSEN.2025.3564297.
\bibitem{belloni2006}
F.~Belloni and V.~Koivunen, ``Beamspace transform for UCA: Error analysis and bias reduction,'' \emph{IEEE Trans. Signal Process.}, vol.~54, no.~8, pp.~3078--3089, 2006.
\bibitem{shiku2023}
K.~Shiku, T.~Nara, and Y.~Gotoh, ``Circumferential localization of a crack in cylindrical ferromagnetic rods based on the Fourier coefficients of the radial directional magnetic flux leakage,'' \emph{IEEE Trans. Magn.}, vol.~59, no.~11, Art.~no.~6200705, 2023.
\bibitem{shiku2026}
K.~Shiku, N.~Shigematsu, Y.~Kuwahara, Y.~Gotoh, and T.~Nara, ``Noise-robust method using sparsity for locating a crack in a steel rod based on the Fourier coefficients of the leakage magnetic flux,'' \emph{AIP Advances}, vol.~16, no.~2, Art.~no.~025320, 2026, doi: 10.1063/9.0001008.
\bibitem{dlmf}
NIST, \emph{Digital Library of Mathematical Functions}, Secs.~10.29 and 10.32. [Online]. Available: \url{https://dlmf.nist.gov/10}
\bibitem{segura2011}
J.~Segura, ``Bounds for ratios of modified Bessel functions and associated Tur\'an-type inequalities,'' \emph{J. Math. Anal. Appl.}, vol.~374, no.~2, pp.~516--528, 2011.
\bibitem{kay}
S.~M.~Kay, \emph{Fundamentals of Statistical Signal Processing, Volume I: Estimation Theory}. Englewood Cliffs, NJ, USA: Prentice-Hall, 1993.
\end{thebibliography}
\end{document}